\documentclass[runningheads]{llncs}

\usepackage[T1]{fontenc}
\usepackage[utf8]{inputenc}
\usepackage{graphicx}
\usepackage{float}
\usepackage{amsmath,amssymb}
\usepackage{booktabs}
\usepackage{array}
\usepackage{xcolor}
\usepackage{tikz}
\usetikzlibrary{positioning, arrows.meta, fit, backgrounds, calc}
\usepackage{hyperref}
\hypersetup{colorlinks=true, linkcolor=blue!50!black, citecolor=blue!50!black,
            urlcolor=blue!50!black}
\usepackage{orcidlink}

\usepackage{newunicodechar}
\newunicodechar{ʿ}{\textquoteleft}   %
\newunicodechar{ʾ}{\textquoteright}  %
\newunicodechar{ā}{\=a}
\newunicodechar{ī}{\=\i}
\newunicodechar{ū}{\=u}
\newunicodechar{Ā}{\=A}
\newunicodechar{Ī}{\=I}
\newunicodechar{Ū}{\=U}
\newunicodechar{ḥ}{\d{h}}
\newunicodechar{Ḥ}{\d{H}}
\newunicodechar{ḍ}{\d{d}}
\newunicodechar{Ḍ}{\d{D}}
\newunicodechar{ṣ}{\d{s}}
\newunicodechar{Ṣ}{\d{S}}
\newunicodechar{ṭ}{\d{t}}
\newunicodechar{Ṭ}{\d{T}}
\newunicodechar{ẓ}{\d{z}}
\newunicodechar{Ẓ}{\d{Z}}

\begin{document}
\raggedbottom

\title{Wikis That Disagree:\\
  Pluralism as a Representation Primitive for Deliberative Knowledge Systems}

\titlerunning{Wikis That Disagree}

\author{Yousef Attia\orcidlink{0009-0006-6744-7968} \and
  Jaros\l{}aw A. Chudziak\orcidlink{0000-0003-4534-8652}}
\authorrunning{Attia and Chudziak}
\institute{Warsaw University of Technology, Warsaw, Poland\\
  \email{\{yousef\_ahmed\_elsayed.attia.stud, jaroslaw.chudziak\}@pw.edu.pl}}

\maketitle

\begin{abstract}
Cooperative information systems increasingly rely on LLM-curated shared
knowledge bases: schema-constrained archives that accumulate structured
evidence across queries rather than re-deriving it from scratch on every call.
In pluralistic domains, where stakeholders share the same evidence but reach
materially different conclusions, such systems face a structural problem:
consolidating per-stakeholder positions into a single shared record destroys
the attribution that distinguishes one position from another, and no retrieval
or reasoning layer can reconstruct attribution that was discarded at curation
time. The question is whether encoding pluralism as a schema constraint on
every record in the shared knowledge base changes what a system can faithfully
report, compared to encoding it as routing logic that handles only anticipated
query types.

We present Mushawara and instantiate the design in Islamic jurisprudence, a
domain with four living Sunni schools of law and a millennium of catalogued,
attributed disagreements, whose LLM-curated wiki mandates parallel per-school
tracks on every page, populated by a four-stage ingest pipeline and queried by
a five-agent deliberative multi-agent system. On a 30-item
attribution-faithfulness probe, Mushawara produces cited, school-attributed
answers for \textbf{73.3\%} of queries (95\% CI [54\%--88\%]) versus
\textbf{0\%} for both a raw-LLM and a RAG baseline drawing on the same
underlying evidence. Where the wiki holds a relevant page, every answer is
correct and attributed; where it does not, the system falls to chance, cleanly
isolating corpus coverage as the binding constraint. Any cooperative information
system in a domain where stakeholders share evidence but draw materially
different conclusions benefits from per-stakeholder tracks in the shared
knowledge base rather than routing logic constrained to anticipated query types.

\end{abstract}

\section{Introduction}\label{sec:intro}

Consider a simple question: \emph{where should the hands be placed during the
standing posture in prayer?} In Islamic jurisprudence this has four
simultaneous correct answers. The Ḥanafī school holds the hands below the
navel; the Mālikī school lowers them to the sides; the Shāfiʿī school places
them on the chest; the Ḥanbalī school holds them at or above the navel.
A practitioner querying an AI system deserves all four, attributed to their
respective traditions. The requirement for per-authority attributed answers
is not confined to religious law; it arises in any domain where multiple
authorities share the same evidence but draw materially different conclusions.

Current systems handle this kind of diversity through routing. A dispatcher
identifies certain query categories (zakat calculations, inheritance
distributions) as school-sensitive and branches them to specialist handlers
that internally enumerate school positions. Anything outside that set is
answered from a consolidated knowledge base, because no handler has been
written for it. The closest such system, Fanar-Sadiq~\cite{fanar-sadiq},
follows this design, and an independent evaluation~\cite{sacred-or-synthetic}
reports it achieving 37\% fully correct answers in English zero-shot, 38\%
partially correct, and 26\% fully wrong. Under basic abstention prompting,
performance degrades further. The failure mode is structural rather than a
prompt-engineering artifact.

The diagnosis is precise: these systems treat pluralism as a
\emph{routing primitive} (special-case branching in the dispatcher)
rather than a \emph{representation primitive}, baked into the schema of every
knowledge-base page. Any comparative question for which no specialist handler
exists is answered from school-agnostic content, because the underlying
representation contains no per-school structure for the reasoning layer to
draw on. Karpathy~\cite{karpathy-llm-wiki} popularised the design pattern of an
LLM-maintained, schema-constrained wiki as a substrate for persistent
knowledge curation; what such a wiki must represent in a pluralistic domain
remains open. The question this paper asks is whether encoding pluralism as
a schema constraint on every page in the knowledge base changes what a system
can faithfully report, compared to encoding it as routing logic that handles
only anticipated query types.

We address this by making pluralism a property of the knowledge representation
rather than the routing logic: an LLM-curated wiki whose schema mandates a
separate, parallel track for each school on every page, populated from classical
juristic sources and queried by a deliberative pipeline whose agents read those
tracks rather than reconstructing school positions at answer time.

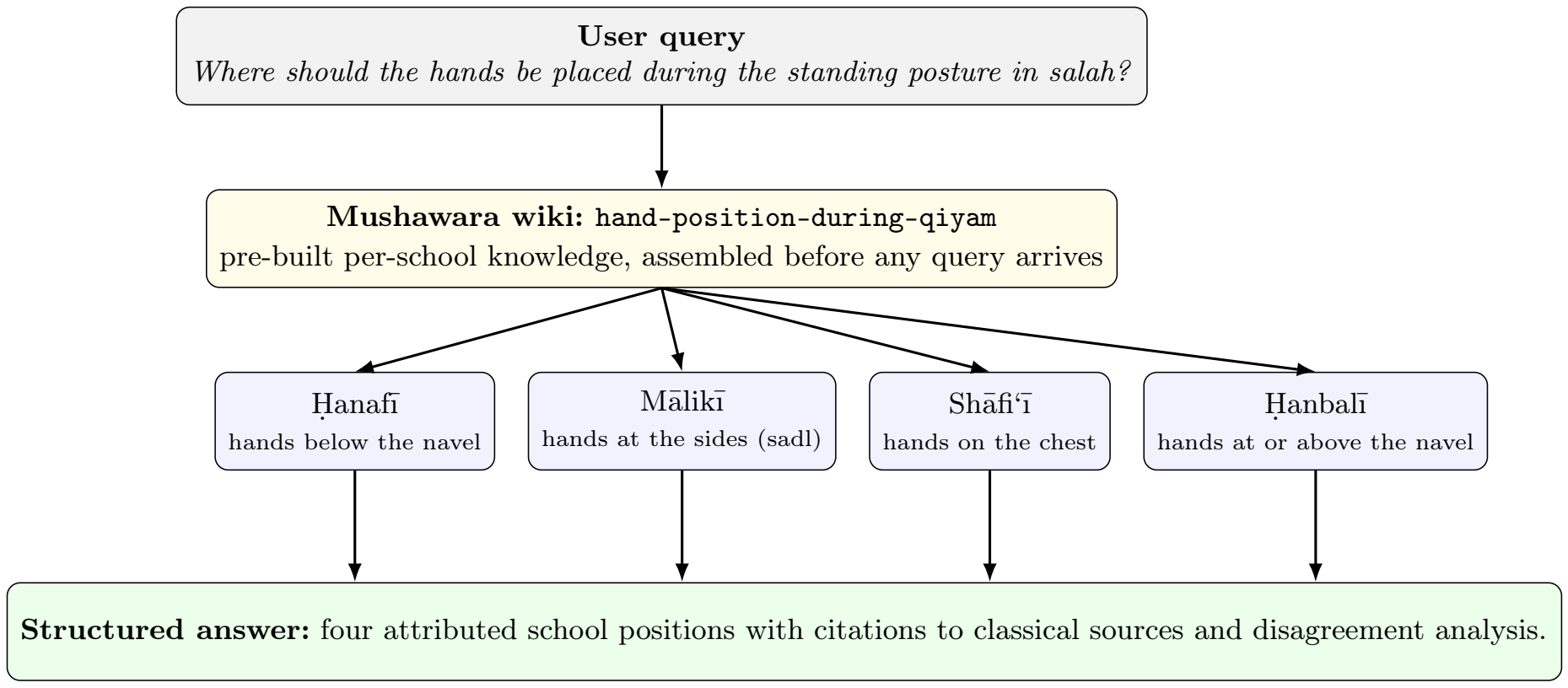
\begin{figure}[t]
\centering
\resizebox{\textwidth}{!}{%
\begin{tikzpicture}[
  node distance=0.9cm and 0.35cm,
  box/.style={draw, rounded corners, align=center, font=\small,
              minimum height=1.05cm, inner sep=4pt},
  schoolbox/.style={box, fill=blue!5, minimum width=2.2cm},
  arrow/.style={-{Latex[length=2mm]}, thick}
]
  \node[box, fill=gray!10, minimum width=4.6cm] (q)
    {\textbf{User query}\\\emph{Where should the hands be placed during the standing posture in salah?}};

  \node[box, fill=yellow!10, below=of q, minimum width=8.8cm] (page)
    {\textbf{Mushawara wiki: \texttt{hand-position-during-qiyam}}\\[1pt]
     pre-built per-school knowledge, assembled before any query arrives};

  \node[schoolbox, below=of page, xshift=-3.3cm] (h)  {Ḥanafī\\\scriptsize hands below the navel};
  \node[schoolbox, right=of h]                  (m)  {Mālikī\\\scriptsize hands at the sides (sadl)};
  \node[schoolbox, right=of m]                  (s)  {Shāfiʿī\\\scriptsize hands on the chest};
  \node[schoolbox, right=of s]                  (b)  {Ḥanbalī\\\scriptsize hands at or above the navel};

  \node[box, fill=green!8, below=1.2cm of m, xshift=1.1cm,
        minimum width=8.8cm] (out)
    {\textbf{Structured answer:} four attributed school positions with
      citations to classical sources and disagreement analysis.};

  \draw[arrow] (q) -- (page);
  \draw[arrow] (page.south) -- (h.north);
  \draw[arrow] (page.south) -- (m.north);
  \draw[arrow] (page.south) -- (s.north);
  \draw[arrow] (page.south) -- (b.north);
  \draw[arrow] (h.south) -- (out.north -| h.south);
  \draw[arrow] (m.south) -- (out.north -| m.south);
  \draw[arrow] (s.south) -- (out.north -| s.south);
  \draw[arrow] (b.south) -- (out.north -| b.south);
\end{tikzpicture}}
\caption{Mushawara: a free-form query arrives; the wiki already holds
pre-built per-school knowledge for the relevant question; the output is a
structured answer with each school's position attributed and cited. The
representational work happens at ingest time, before any query, so any
comparative question can be answered, not only those anticipated by routing
logic.}
\label{fig:hook}
\end{figure}

We test this by evaluating three questions: whether the pipeline produces a
coherent wiki from a classical comparative source at research-usable quality;
whether the deliberative pipeline adds citation coverage that baselines using
the same evidence cannot provide; and whether that coverage scales predictably
with corpus size or is bounded by source school coverage. The experimental
study confirms the first two and reveals an informative non-monotonicity on
the third: adding a second, single-school source reduces retrieval coverage
on some probe items, establishing that source quality matters more than source
quantity for comparative question answering.
Figure~\ref{fig:hook} shows what Mushawara takes as input, what it produces,
and where the representational work lives.

This paper makes four contributions. We present a typed masala-page schema
that mandates per-school tracks on every page and treats their absence as a
lint-detectable defect, making representational completeness a verifiable
property. We build a four-stage deterministic ingest pipeline whose
source-topic-key routing assembles comparative multi-school pages from
classical sources, with every LLM call logged and every run replayable at
zero token cost. We design a five-agent deliberative pipeline in which four
school agents read their school's pre-built track and a verification agent
checks citations back to the raw corpus. We evaluate with a 30-item
attribution-faithfulness probe showing that Mushawara produces cited,
school-specific answers for 73.3\% of queries (CI [54\%--88\%]) versus 0\%
for both baselines, with perfect attribution on all wiki-matched items
(100\%, CI [85\%--100\%]).

Section~\ref{sec:related} reviews related work on pluralistic QA, LLM wikis,
and deliberative systems. Section~\ref{sec:problem} describes the problem and
approach. Sections~\ref{sec:wiki}--\ref{sec:query} describe the wiki schema,
ingest pipeline, and query pipeline. Section~\ref{sec:eval} evaluates the
three questions; Sections~\ref{sec:discussion} and~\ref{sec:conclusion}
discuss findings and conclude.

\section{Background and Related Work}\label{sec:related}

Mushawara sits at the intersection of three research threads: pluralism in
QA systems, LLM wikis as a representation primitive, and deliberative
knowledge systems.
Each thread supplies something the system needs; what none of them supplies,
alone or in combination, is the central commitment this paper makes.

\paragraph{Pluralism in QA systems.}
Fanar-Sadiq~\cite{fanar-sadiq} is the most directly comparable system: a
multi-agent architecture in which a dispatcher routes queries to specialist
handlers (Qurʾān, hadith, fatwa retrieval, zakat calculator, inheritance
solver), with madhhab sensitivity restricted to the zakat and inheritance
calculators. The Sacred-or-Synthetic study~\cite{sacred-or-synthetic} reports
Fanar at 37\% fully correct, 38\% partially correct, and 26\% fully wrong in
English zero-shot, with performance worsening under abstention prompting, a
result this paper takes as evidence that routing-based pluralism does not
generalise from the calculator subset to comparative QA at large. Adjacent
work includes a 73K-item non-factoid QA dataset over Quranic and hadith
texts~\cite{islamicqa-nonfactoid} and IslamicFaithQA~\cite{islamicfaithqa},
a 3,810-item bilingual benchmark with atomic single-gold answers, both
targeting factual reliability but not per-school attribution faithfulness on
comparative questions. IslamicLegalBench~\cite{islamiclegalbench-2602.21226}
directly addresses the pluralist setting with 718 instances across thirteen
tasks and seven schools, but does not study whether a structured representation
layer changes what a reasoning system can attribute. Parallel work applies
multi-agent routing to legislative knowledge integration in civil law
systems~\cite{matak-trustworthy-legal-2026}; that system likewise dispatches
queries to specialised agents per legal act and does not represent
multi-school attribution in its knowledge base. That is the gap Mushawara fills.

\paragraph{LLM wikis as a representation primitive.}
Karpathy~\cite{karpathy-llm-wiki} crystallised the wiki pattern: an LLM-owned,
append-only structured knowledge store, governed by a schema and separated
from raw sources, that compounds over time rather than re-deriving from scratch
on every query. Mushawara adopts the wiki layer but adds a discipline its
predecessors did not need: the schema is not merely descriptive but
\emph{lints} for the absence of mandatory per-school tracks, treating omission
of a school as a verifiable defect rather than a stylistic choice. This is
what it means for pluralism to be a \emph{representation primitive}: it is
encoded in the schema of every page, not in the query handlers that sit above
it.

\paragraph{Deliberative knowledge systems.}
The general pattern of multi-agent debate as a quality-control mechanism over
single-LLM output is established by Du et al.~\cite{multi-agent-debate-foundational}
and subsequent work. HuggingGPT-style~\cite{hugginggpt} role-typed pipelines
likewise separate a router from specialist workers, which is structurally
similar to Mushawara's five-agent design. Recent work has applied structured
multi-agent deliberation to argument classification~\cite{baba-dialectical-refinement-2026},
verifiable legal reasoning with formalised knowledge~\cite{sadowski-legal-reasoning-2025},
and explanatory equilibrium as a coordination mechanism~\cite{banka-explanatory-equilibrium-2026}.
Mushawara's school agents do not argue for their school in the adversarial
sense; they read their school's track and report what it says. Without a
schema that physically separates school tracks in the knowledge base, this
role-typing is cosmetic: any agent can produce any position, and the
deliberation collapses to a vote. With the representation, role-typing is
faithful by construction. The combination of a knowledge base whose schema
enforces per-stakeholder structure and a deliberative pipeline that reads
that structure is what this paper means by a \emph{deliberative knowledge
system}: the representation and the reasoning pipeline are designed as a unit.

\section{Problem, Approach, and Methods}\label{sec:problem}

In Islamic jurisprudence, a \emph{madhhab} is one of four living Sunni schools
of law (Ḥanafī, Mālikī, Shāfiʿī, Ḥanbalī), sharing scriptural sources but
diverging on specific rulings through hermeneutic differences catalogued in the
classical \emph{ikhtilāf} literature. Shīʿī traditions are out of scope. A
\emph{masala} (jurisprudential question) is the system's atomic curation
unit, one masala per wiki page, with per-school positions stored as parallel
tracks so that omitting a school is observable as schema non-compliance rather
than a stylistic gap.

Two scenarios anchor the system's design.
A researcher in computational legal informatics needs a knowledge base that
captures the four-school divergence on each jurisprudential issue, not
collapsed to a single answer or buried inside a calculator, so she
can study how LLM-mediated reasoning preserves or erases that divergence at
query time.
A researcher comparing fiqh QA systems needs to know whether a system's
answer to ``what does each school say about X?'' names the right ruling for
each school, with citations that resolve to classical sources, rather than
merely whether the system produced a fluent paragraph about X.

Both scenarios share an evaluation primitive that factual-accuracy benchmarks
alone do not satisfy: \emph{attribution faithfulness}, the property that a
system's report of school $s$'s position on a given masala is recognisable
to a specialist as that school's actual position rather than a generic average
over all four. A system can score well on a school-agnostic benchmark and
still fail attribution faithfulness on comparative queries, which is precisely
the failure mode the diagnosis predicts.

The design goal follows directly: a curated knowledge base that holds, for
every masala, an explicit per-school track for each of the four schools (or an
\emph{absent}-marker explaining why it is missing); a query operation that
returns, for any well-formed comparative question, the four tracks of the
relevant page plus a uniformity or ikhtilāf judgement with citations to the
raw corpus; and monotone ingest, so that adding a new source refines existing
tracks rather than destroying them.

\section{The Mushawara Wiki}\label{sec:wiki}

A downstream agent that reads a masala page is forced by the page structure
to encounter four positions or explicitly handle their absence, not because
the agent has been prompted to look for them, but because the schema leaves
no other option. This section
describes the schema and the lint discipline that enforces it.

\subsection{Schema and Controlled Vocabularies}\label{sec:wiki:schema}

Every masala page is a single Markdown file with a YAML frontmatter block
and a fixed sequence of body sections. The frontmatter declares the
machine-readable identity of the page; the body sections expose the parallel
per-school tracks in a form a downstream agent can consume.

The frontmatter mandates seven fields: a \texttt{masala\_id} whose value
is a kebab-case slug, a plain-English \texttt{title}, a category list
drawn from a controlled vocabulary, a \texttt{schools\_covered} subset
of the four schools (Shīʿī traditions are not silently extended into this
list), and three structural-status fields:
\texttt{uniformity\_status} (present, absent, claimed-with-dissent),
\texttt{ikhtilaf\_status} (present, absent, unresolved), and
\texttt{structural\_confidence} (high, medium, low). The
\texttt{last\_updated} field is set by the writer on every mutation, so
that the lint layer can detect stale grounding.

The body follows a fixed sequence. A \emph{Position Summary} table gives
one row per school with the ruling in one sentence and a primary citation.
For each school in \texttt{schools\_covered}, a dedicated section provides
a one-sentence ruling, an opinion type (\emph{dominant}, \emph{minority},
\emph{disputed}), an evidence list whose citations match a strict regex, and
optional notes. An \emph{Ikhtilāf Analysis} section records the root cause
from a controlled list (linguistic interpretation, hadith authenticity,
hadith abrogation, claimed consensus, analogical dispute, public interest,
custom, or other) and cross-references to related pages. A \emph{Source
Grounding} table records, per evidence item, the source identifier, type,
hadith grading and grading source (with Albānī gradings always recorded as
\texttt{other:albani} and flagged), the schools using that evidence, the
ingest date, the extraction model, an extraction confidence score, and the
raw source file path. A \emph{Lint Status} checklist closes the page.

Citations follow a typed regex with six families (Qurʾān verses, hadith
references, seeded consensus, companion reports, historical fatwā, and
juristic positions). The sixth family,
\texttt{Jurist[<source>:<locator>:<madhhab>]}, is new to this work: it
makes a source like al-Jazīrī addressable at the granularity of a single
school's footnote on a single sub-issue.

\subsection{Lint Discipline}\label{sec:wiki:lint}

Constraint-based quality enforcement at write time is established
practice: Wikidata's 32 property constraint types, formalised as SHACL
shapes and executable SPARQL queries, illustrate the same discipline at
encyclopedia scale~\cite{ferranti-wikidata-constraints-2024}.
Lint is the mechanism by which schema compliance becomes a check rather
than a hope. We specify six rules, and we are explicit about their
enforcement status: rules 1--3 are verified invariants that the schema
alone can check at write-time and that every ingested page must satisfy;
rules 4--6 are a roadmap requiring corpus-level cross-references (a
hadith grading database and a citation resolver) not yet loaded into the
ingest store. The mechanically verified claim is scoped to rules 1--3;
rules 4--6 emit \emph{pending review} markers and will be promoted once
the extended corpus infrastructure is wired in.

The verified invariants (rules 1--3), enforced at write-time on every
ingested page, are: (1) all four schools covered or each absent school
marked \emph{absent} with a reason; (2) no intra-school contradiction in a
single track's evidence list; (3) no hierarchy tension between a hadith
citation and its claimed grading source.
The roadmap (rules 4--6), currently emitting \emph{pending review} markers,
adds: (4) no stale grounding; (5) no circular cross-reference between
Ikhtilāf Analysis blocks; (6) every hadith citation resolves against the raw
corpus.

\section{Knowledge Ingest}\label{sec:ingest}

Given a wiki schema that mandates per-school tracks, the next question is
where those tracks come from. Automated construction of structured knowledge graphs from unstructured
text is a well-studied problem~\cite{zhong-kg-construction-survey-2023,xu-generative-ie-survey-2024};
LLM-based multi-stage extraction pipelines have demonstrated the pattern
across scientific domains~\cite{dagdelen-structured-ie-2024}.
Our pipeline instantiates this approach for classical juristic sources.
The answer is a four-stage ingest pipeline
that takes chunks of classical juristic text as input and produces
schema-conformant masala pages as output. Each stage's output is the next
stage's input, every stage persists its output to disk, and the pipeline
is replayable end-to-end at zero LLM cost from Stage-1 cached extractions,
a property that matters when iterating on routing heuristics without
paying the extraction bill twice.

\subsection{The Four Stages}\label{sec:ingest:stages}

\emph{Stage 1 (Extraction)} takes a chunk of raw source text and produces a
typed extraction record: a candidate \texttt{topic\_title}, a candidate
\texttt{masala} identifier, the per-school rulings the chunk explicitly
attributes, the citations it provides, and a deterministic
\texttt{source\_topic\_key} naming the chunk's location inside its source.
The extraction prompt gates on explicit school markers; chunks without any
of the four marker phrases are not coerced into a four-school output.

\emph{Stage 2 (Routing)} decides whether an extraction belongs on an
existing masala page or warrants a new one, following the entity linking
tradition of deterministic candidate generation followed by similarity-based
disambiguation~\cite{shen-entity-linking-2015,shen-entity-linking-deep-2021}.
Routing is two-layered: a deterministic layer matches on (\texttt{source\_file},
\texttt{source\_topic\_key}), so that all per-school fragments of the same
source paragraph collapse onto the same page rather than minting one masala
per school. If no such match exists, a lexical embedder (hashing by default;
any dense embedder plugs in via the interface) finds the top-1 cosine match
above a configurable threshold (currently 0.55). The deterministic layer
carries most of the load when ingesting comparative sources whose own
structure already groups school positions; the embedder layer handles
cross-source matching where marker conventions differ.

\emph{Stage 3 (Synthesis)} is deterministic. Given an extraction record and
a routing decision, it writes a masala page conforming to the schema, grows
existing sections only, never overwriting, and preserves a byte-exact
state hash for every page so later mutations from a different source are
checkable for drift.

\emph{Stage 4 (Provenance)} logs every LLM call to a per-run
\texttt{llm\_calls.jsonl} with model identifier, prompt hash, ISO timestamp,
role, and response text; appends a structured entry to the wiki's
\texttt{log.md} for every page mutation; and updates a \texttt{state\_hash}
column in the run's staging database, letting \texttt{mushawara-replay}
reproduce the wiki from cached extractions without re-incurring LLM cost.

\subsection{What the Pipeline Produced}\label{sec:ingest:results}

We applied the pipeline to al-Jazīrī's \emph{Kitāb al-Fiqh ʿalā al-madhāhib
al-arbaʿa}~\cite{al-jaziri} as the first comparative source. It requires the
least preprocessing of the canonical Sunni four-school compendia: it carries
explicit school markers on each sub-issue (\textit{al-Ḥanafiyya qālū:} etc.),
and its Shamela surface is clean Arabic, not OCR.

We scraped 2,230 pages from the Shamela edition (book 9849); each page
carries multiple sub-issues with per-school markers, yielding 5,709
per-(sub-issue, school) extraction units after chunking.
Section~\ref{sec:eval:wiki} reports the full page
counts, four-school yield, and routing-variant comparison.

The source-topic-key primitive is the decisive routing mechanism: without it,
per-school fragments of the same topic scatter across separate pages and the
comparative structure is permanently lost; no post-hoc retrieval step can
recover it.

\section{Query Pipeline}\label{sec:query}

\begin{figure}[t]
  \centering
  \includegraphics[height=0.42\textheight,keepaspectratio]{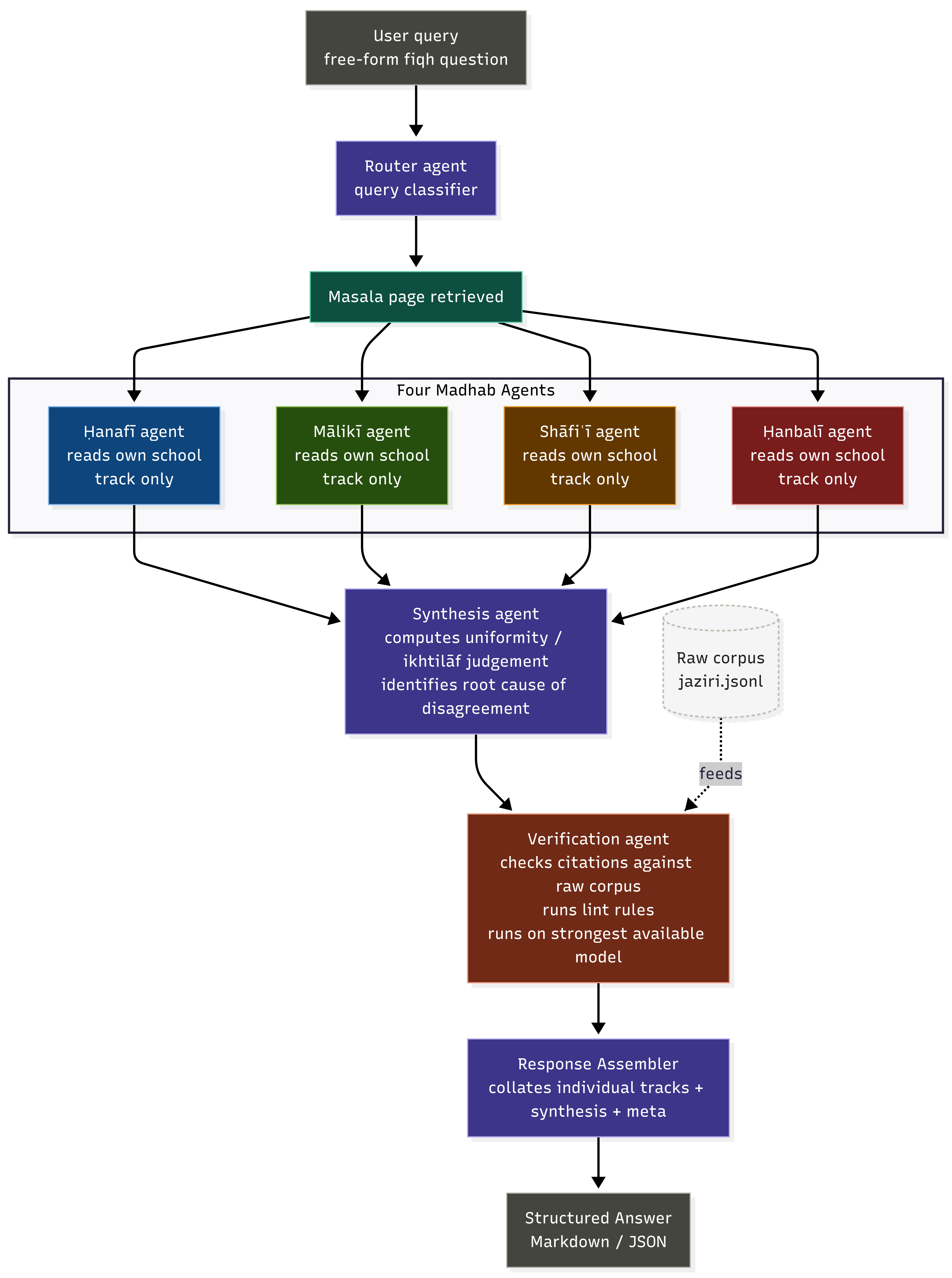}
  \caption{Five-agent query pipeline. The Router retrieves the relevant masala
    page; four School Agents read only their school's track; the Synthesis
    Agent computes the uniformity/ikhtilāf judgement; the Verification Agent
    checks citations against the raw corpus; the Response Assembler produces
    the final structured answer.}
  \label{fig:query}
\end{figure}

The query layer takes a free-form fiqh question and produces a structured
answer in which each school's position is reported under its own attribution,
accompanied by a uniformity or ikhtilāf judgement and supporting citations
from the wiki. Five agent roles cooperate to produce this answer, and their
model assignments are independent so the same pipeline can run heterogeneous
open-weight backbones. Figure~\ref{fig:query} shows the complete flow.

\subsection{Agent Roles}\label{sec:query:roles}

The \emph{Router} reads the query and the wiki index and retrieves the
relevant masala page or set of pages. Its job is retrieval-with-typing, not
substantive interpretation: it ensures that all four school agents downstream
read the same page and therefore reason about the same masala.

The four \emph{School Agents} (Ḥanafī, Mālikī, Shāfiʿī, Ḥanbalī) run in
parallel. Each reads only its school's track on the selected page, augmented
with the page's Source Grounding rows, and produces a position statement plus
supporting citations. School Agents are not adversaries arguing for their
school; they are readers reporting what their school's track says. This is
the role specialisation the representation makes possible; without per-school
tracks in the knowledge base, there is nothing school-specific for each agent
to read.

The \emph{Synthesis Agent} consumes the four position statements, computes a
structural uniformity or ikhtilāf judgement, and identifies the root cause
of any divergence using the same controlled list the wiki schema uses. It does
not collapse positions into a recommendation.

The \emph{Verification Agent} checks every citation back to the raw corpus,
flags unresolvable citations, and runs the lint rules (\S\ref{sec:wiki:lint})
on the produced answer. In our reference configuration it runs on the
strongest available model, while school agents run on the cheapest competent
backbone, reflecting the different error costs of the two roles.

A final \emph{Response Assembler} formats the verified structured result and
appends the mandatory disclaimer (\emph{not a fatwā, not a religious ruling}).
The assembler is a deterministic template, not an LLM call, because the
disclaimer is non-negotiable and must not be subject to generation drift.
A model registry maps each role to a per-provider model identifier; the
evaluation in this paper runs all roles on Groq with
\texttt{llama-3.3-70b-versatile}.

\section{Evaluation}\label{sec:eval}

Our experimental study evaluates the three questions in turn. The first asks
whether the pipeline produces a usable wiki; the second asks whether the MAS
adds attribution value over baselines that use the same evidence; the third
asks whether that coverage scales predictably with corpus size. Each question
has a dedicated measurement setup, and together they form a coherent argument
for the representation-first design.

All source code and run artefacts are available at
\url{https://github.com/Deeperr0/mushawara}.
Every LLM call in every reported run is logged with model, prompt hash,
timestamp, role, and response, so any number in the tables below is
replayable from cached extractions without re-incurring LLM cost.

\subsection{Wiki Construction and Coherence}\label{sec:eval:wiki}

We measure two properties of the wiki the pipeline produces: \emph{yield}
(how many four-school comparative pages emerge per thousand extracted rows)
and \emph{coherence rate} (of the four-school pages produced, what fraction
are semantically coherent in the sense that all four school tracks discuss the
same micro-topic rather than four neighbouring topics that share a chunk).

The coherence rate is the crucial number. A pipeline that produces many
four-school pages but where most silently mix topics is worse than one that
produces fewer, cleaner pages, because the downstream MAS has no way to detect
topic drift inside a school track.

\paragraph{Routing variant as evidence.}
The strongest evidence for the representation-vs-routing thesis comes from
the controlled routing-variant replay described in \S\ref{sec:ingest:results}.
Three variants on 54 cached extractions: lexical embedder alone (22~pages,
\textbf{0 four-school}), deterministic page-id routing (7~pages,
\textbf{1 four-school}), deterministic sub-issue routing / current system
(13~pages, \textbf{3 four-school}). The deterministic source-topic-key
primitive reduces page fragmentation by roughly 3$\times$ and lifts four-school
yield from 0 to 3 on this subset. This is what the representation-as-primitive
thesis predicts: the comparative structure must be assembled at ingest time,
not reconstructed at query time, because once per-school fragments are
scattered across separate pages the comparative structure is gone.

\paragraph{Pilot coherence.}
Manual inspection of the three four-school pages produced by sub-issue routing
on the 30-page pilot subset found one semantically coherent page
(\texttt{purification-of-impure-substances}) and two heterogeneous pages (one
mixing Mālikī commentary on animal purity with Shāfiʿī, Ḥanafī, and Ḥanbalī
commentary on khamr-to-vinegar conversion). This \textbf{33\% pilot coherence
rate} revealed that al-Jazīrī's own structure is sometimes too coarse:
his main-text $(N)$ markers and footnote $(N)$ blocks do not always address
the same micro-topic, so byte-exact chunking alone cannot guarantee semantic
alignment across school tracks.

\paragraph{Full pipeline and Stage-4 coherence splitting.}
After running Stage-4 coherence deduplication over the complete al-Jazīrī
ingest, the wiki contains \textbf{1,211 unique masala topics} resolved into
\textbf{1,579 index pages}. Of these, \textbf{71 carry all four school tracks}
(5.9\% four-school yield). For every multi-school page, Stage-4 checks whether
all tracks discuss the same micro-topic; if not, it proposes a split into
sibling masalas named with a \texttt{-split-N} suffix. Stage-4 flagged
\textbf{351 topics} (29\% of base topics) as semantically heterogeneous and
split them, producing \textbf{368 sibling pages}. The 29\% split rate is
directionally consistent with the 33\% pilot incoherence rate. After splitting,
each page is internally coherent by construction, and the 71 remaining
four-school pages are precisely those the source already presented at
sufficient grain.

\subsection{Attribution Faithfulness of the MAS}\label{sec:eval:mas}

This section tests one primary claim and one design-validity check. The primary claim
is citation coverage: that the MAS produces structurally attributed answers
which raw-LLM and RAG baselines cannot provide by construction. The design
check is MCQ accuracy: probe items are deliberately canonical (well-attested
positions expected to be in training data), so the parametric baseline should
score near ceiling and accuracy differences between conditions are not
meaningful. This design equates expected accuracy across conditions and isolates
citation coverage as the sole variable under study.

Two existing benchmarks would be the most direct comparators:
IslamicLegalBench~\cite{islamiclegalbench-2602.21226} (718 pluralist instances
across thirteen tasks, seven schools, 38 juristic texts) and the Fiqh track of
IslamicMMLU~\cite{islamicmmlu-2603.23750} (4,000 MCQs). Both are 2026 preprints
whose evaluation data are not yet publicly released; results will be added in the
camera-ready version. The custom probe set below is the primary attribution-faithfulness result.

\paragraph{Probe-set design.}
We construct a \textbf{30-item attribution-faithfulness probe} spanning seven
fiqh categories (tahara, salah, nikah, zakah, hudud, muamalat, halal) and
covering both cross-school divergences and cross-school uniformity cases.
Ground-truth answers are drawn from Bidāyat al-Mujtahid~\cite{bidayat}, which
is held out from the ingest corpus so evaluation does not contaminate the coherence study.
Each item is a four-option MCQ whose correct option names the school-specific
divergence or uniformity pattern; every correct answer is expected to be
well-attested in a GPT-class model's training data, which is how canonicity
equates accuracy across conditions.

\paragraph{Configurations.}
(1)~\emph{Parametric baseline}: Mistral-Small answers from training data only,
no retrieval. (2)~\emph{RAG baseline}: top-3 chunks retrieved from
\texttt{jaziri.jsonl} using the same HashingEmbedder as the wiki router
(a locality-sensitive hash embedder with no learned parameters and zero
API cost, configurable by n-gram width),
concatenated as unstructured Arabic prose context and answered by
Mistral-Small. (3)~\emph{Mushawara}: the
full five-agent pipeline over the structured wiki. The RAG baseline is the
critical comparison: it holds evidence constant and isolates the schema's
contribution.

\paragraph{Results.}
Table~\ref{tab:probe} summarises the results. The parametric baseline achieves
\textbf{96.7\%}, confirming that these are canonical positions the backbone
model absorbed from training data. The RAG baseline achieves \textbf{86.7\%}
(26/30), identical to Mushawara's overall accuracy. The schema does not improve
MCQ accuracy on canonical questions, as expected by design. What the
schema provides is entirely in \textbf{citation coverage}: Mushawara produces a
masala ID and per-school ruling trail for \textbf{73.3\%} of queries
(CI [54\%--88\%]); both baselines produce none. On the 22 wiki-matched items,
accuracy is \textbf{100\%} (CI [85\%--100\%]) and every answer carries a
citation. On the 8 unmatched items, the system performs at chance (50\%,
CI [16\%--84\%]), consistent with the random-choice hypothesis and confirming
that unmatched items should be treated as abstentions rather than confident
predictions. Item-level inspection identifies two failure sub-types:
\emph{routing interference} (4 items), where the relevant topic is present in
the corpus but Stage-2 assigned its chunks to an adjacent page so the Router
returns no match, and \emph{corpus gap} (4 items), where the relevant section
of al-Jazīrī has not yet been ingested.
The 4 errors that both RAG and Mushawara make occur on the routing-interference
items, where the HashingEmbedder retrieves irrelevant chunks regardless of the
schema; the accuracy bottleneck is retrieval coverage, not the schema or the
reasoning agents.

\begin{table}[h]
\centering
\caption{Probe-set results (30 items, 7 categories). Values in square
brackets are 95\% Clopper--Pearson confidence intervals. Citation coverage
is the fraction of responses carrying a valid masala-page citation with
masala ID and per-school ruling. The RAG baseline retrieves raw al-Jazīrī
chunks (same evidence as the wiki) but has no schema and produces no citations.
Match rate is the fraction of queries for which the Router retrieves a
masala page; it is undefined (n/a) for configurations that do not use the
masala-page schema.}
\label{tab:probe}
\begin{tabular}{lcccc}
\hline
\textbf{Configuration} & \textbf{n} & \textbf{Accuracy} &
\textbf{Citation cov.} & \textbf{Match rate} \\
\hline
Parametric baseline (no evidence)    & 30 & 96.7\% {[}83--100\%{]} & 0\%                         & n/a   \\
RAG baseline (raw chunks, no schema) & 30 & 86.7\% {[}69--96\%{]}  & 0\%                         & n/a   \\
Mushawara (wiki schema)              & 30 & 86.7\% {[}69--96\%{]}  & \textbf{73.3\%} {[}54--88\%{]} & 73.3\% \\
\quad wiki-matched                   & 22 & \textbf{100\%} {[}85--100\%{]} & \textbf{100\%}     & ---   \\
\quad no-wiki                        &  8 & 50\% {[}16--84\%{]}    & 0\%                         & ---   \\
\hline
\end{tabular}
\end{table}

Table~\ref{tab:probe}'s two metrics measure different things. The parametric
baseline's citation coverage is structurally zero: a raw LLM has no masala IDs
to report. The operative finding is a coverage--citation trade-off, not an
accuracy comparison: attribution quality is bounded by representation quality,
not reasoning quality. The primary bottleneck is wiki coverage (73.3\%); the
scaling study below examines how it changes as the corpus grows.

\paragraph{Non-canonical pilot.}
A six-item pilot on more specific procedural questions found the parametric
baseline at 5/6 (83.3\%), confirming most items remained canonical for a
GPT-class model. On the single item the parametric baseline failed (minimum
congregation for Friday prayer, where it incorrectly attributed the 40-person
threshold to the Ḥanafī rather than the Shāfiʿī and Ḥanbalī schools), Mushawara
answered correctly and cited the relevant wiki page. The two items Mushawara
missed are canonical ones the parametric model answered correctly, suggesting
wiki coverage on these sub-topics is partial. Mushawara achieved
\textbf{100\% citation coverage} across all six items versus 0\% for both
baselines. Constructing a proper non-canonical stratum requires held-out human
annotation or access to manuscripts not yet digitised; this remains the primary
limitation of the current evaluation.

\subsection{Preliminary Scaling Exploration}\label{sec:eval:scaling}

This section asks whether attribution coverage scales predictably with corpus size.
We note upfront that this is a preliminary exploration with two corpus sizes
and no multi-ordering control; the full trajectory and ordering experiment are
reserved for future work. We report the results here because the
non-monotonicity finding is informative regardless.

We ingest 80 chunks from pages 100--250 of al-Mughnī (Ibn Qudāma)~\cite{al-mughni}
(Shamela book 6910, al-Turkī edition), covering Kitāb al-Ṭahāra. The pipeline
produces \textbf{49 new pages} and \textbf{31 updates} to existing pages. The
grow-only writer confirms correct UPDATE behaviour: Ḥanbalī evidence from
al-Mughnī is merged into pages already carrying Ḥanafī, Mālikī, and Shāfiʿī
positions from al-Jazīrī, rather than creating duplicate pages.

\begin{table}[h]
\centering
\caption{Scaling trajectory on the 30-item probe. Source~2 adds 80 chunks
from al-Mughnī's Ṭahāra section. Match rate = fraction of queries retrieving
a masala page; accuracy = MCQ accuracy overall.}
\label{tab:h3}
\begin{tabular}{lcccc}
\hline
\textbf{Corpus} & \textbf{Pages} & \textbf{4-school} &
\textbf{Match rate} & \textbf{Accuracy} \\
\hline
al-Jazīrī only   & 1{,}579 & 71 & 73.3\% & 86.7\% \\
$+$ al-Mughnī 80 & 1{,}628 & 71 & 70.0\% & 83.3\% \\
\hline
\end{tabular}
\end{table}

Table~\ref{tab:h3} reveals a non-monotonicity. Adding al-Mughnī
(single-school, Ḥanbalī) \emph{decreased} both match rate (73.3\%
$\to$ 70.0\%) and accuracy (86.7\% $\to$ 83.3\%), while holding the
four-school count constant at 71. Item-level inspection identifies the
mechanism. For \texttt{probe-010} (nikāḥ: validity of marriage without
guardian consent), the router previously retrieved a four-school al-Jazīrī
page but after al-Mughnī ingest retrieved nothing, likely because al-Mughnī
pages on adjacent topics displaced the correct page in the router's ranked
list. For \texttt{probe-030} (ḥalāl: horse meat), the page was retrieved but
the synthesis agent flipped to an incorrect answer, suggesting that
al-Mughnī's single-school Ḥanbalī content shifted the attribution balance in
the synthesis step.

The non-monotonicity is a routing-interference effect from adding a source
whose school coverage is narrower than the probe questions require. The
implication for the scaling trajectory is clear: the next highest-leverage
ingest is a multi-school comparative source such as al-Majmūʿ (Shāfiʿī) or the
Kuwaiti Fiqh Encyclopedia (four-school structured), not another
single-school source. This corroborates the routing-variant experiment:
multi-school pages require the routing primitive to group per-school fragments
from the same source, and that only happens when the source itself is
comparative.

\section{Discussion and Future Work}\label{sec:discussion}

Three findings from the experimental study deserve closer examination. Two
resist simple optimism; the third shapes the practical agenda most concretely.

\paragraph{Where the representation is structurally imperfect.}
A 33\% pilot incoherence rate and 29\% Stage-4 split rate are not failures:
they show the pipeline faithfully reproducing the source's grain size.
Stage-4's correction mechanism is the appropriate response, not a coarser
chunker.

\paragraph{Generalisation beyond fiqh.}
The representation-first design is domain-agnostic. Consider clinical
decision support: four professional bodies (oncology, cardiology, geriatrics,
palliative care) each hold a position on the same intervention for the same
patient profile. A schema mandating one track per guideline body, with
absence markers when a body has not addressed the question, reproduces
Mushawara's structure exactly. The key requirement is explicit attribution
markers in source documents, precisely what the ingest pipeline exploits
in al-Jazīrī's per-school markers (\textit{al-Ḥanafiyya qālū:} etc.).

\paragraph{Limitations.}
The system covers four Sunni schools only; Shīʿī traditions constitute future
work requiring parallel corpora and are not silently extended into the schema.
The system does not independently authenticate hadith chains; it records the
grading asserted by the cited compilation and flags contested grading sources.
No user-visible output constitutes a fatwā; every response carries a
hardcoded disclaimer. The evaluation relies on Bidāyat al-Mujtahid as ground
truth for attribution; this is one of the strongest available comparative
standards but is itself a curated artefact, not an oracle. The probe items are deliberately canonical; the representation layer's
advantage on non-canonical masāʾil outside training distributions is
the primary target for camera-ready evaluation.

\paragraph{Future work.}
A non-canonical evaluation stratum drawn from held-out chapters of al-Mughnī
and al-Majmūʿ will measure the representation layer's advantage where parametric
models fail. A full scaling trajectory requires a second multi-school source and
multi-ordering controls to isolate source-quality from ingest-order effects. Lint
rules 4--6 will be promoted to verified invariants once a hadith grading database
and citation resolver are wired into the ingest store. The IslamicLegalBench and
IslamicMMLU Fiqh evaluations await public data release.

\section{Conclusion}\label{sec:conclusion}

LLM-curated shared knowledge bases have become a productive substrate for
cooperative information systems, enabling agents to accumulate structured,
reusable evidence across queries rather than re-deriving answers from raw
sources on every call. In pluralistic domains, however, where multiple
authorities share the same evidence but reach materially different conclusions,
this model faces a structural constraint: consolidating per-stakeholder
positions into a single shared record destroys the attribution that
distinguishes one from another, and no retrieval or reasoning layer can
reconstruct attribution that was discarded at curation time. Islamic
jurisprudence is a well-documented instance, with four living schools of law
whose divergences have been catalogued in comparative treatises for over a
millennium. The question this paper asked is whether encoding pluralism
structurally, as a schema constraint on every page in the knowledge base,
changes what a system can faithfully say compared to encoding it as routing
logic that handles only anticipated query types.

We built Mushawara to test that question: a wiki whose schema mandates parallel
per-school tracks on every page, populated by a four-stage pipeline that routes
source fragments deterministically by topic, queried by a five-agent
deliberative MAS. The central finding is a clean separation that only becomes
visible once the representation layer is in place. Where the wiki holds a
relevant page, every answer is correct and fully attributed to classical
sources; where it does not, the system performs at chance, and the
difference between those two strata, confirmed across 30 probe items from
held-out classical sources, shows that attribution quality is bounded by
representation quality rather than reasoning quality. A preliminary scaling
study adds an important nuance: source school coverage matters more than source
volume, because multi-school pages require multi-school sources.

The contribution is a reusable cooperative-IS pattern: per-stakeholder tracks
in the shared knowledge base, schema-enforced completeness, and agents typed to
read rather than advocate. Immediate next steps include ingesting a second
comparative source (al-Majmūʿ or the Kuwaiti Fiqh Encyclopedia) and
constructing a non-canonical evaluation stratum on which parametric models are
genuinely uncertain. Beyond fiqh, the same design applies wherever stakeholders
share evidence but draw materially different conclusions: concurrent
legal jurisdictions, competing clinical guideline bodies, standards committees
with dissenting members. For any such domain, a knowledge base that preserves
those conclusions in parallel, before any agent is asked to reason over them,
is the prerequisite for answers that are attributed rather than merely fluent.

\bibliographystyle{splncs04}
\bibliography{refs}

\end{document}